# From trial to practice: a feasibility study on the sustainable implementation of a clinical decision support system for fall prevention in primary care

Leonie Westerbeek[1,2], Stephanie Medlock[2,6], Annemiek J. Linn[1,2], Jeremy Casper[1], Ameen Abu-Hanna[2,6], Julia C.M. van Weert[1,2]

[1]Amsterdam School of Communication Research/ASCoR, University of Amsterdam, Amsterdam, The Netherlands

[2]Amsterdam Public Health Research Institute, Amsterdam, The Netherlands

[4]Amsterdam UMC location University of Amsterdam, Department of General Practice, Meibergdreef 9, Amsterdam, Netherlands

[5]Amsterdam Public Health Research Institute, personalized medicine, Amsterdam, The Netherlands

[6]Amsterdam UMC location University of Amsterdam, Department of Medical Informatics, Meibergdreef 9, Amsterdam, Netherlands

Correspondence to Leonie Westerbeek, Amsterdam School of Communication Research, University of Amsterdam, Nieuwe Achtergracht 166, 1018 WV Amsterdam, The Netherlands; l.westerbeek@uva.nl; Tel: +31 (0)20 525 3680

**Background:** Clinical decision support systems (CDSSs) can facilitate shared decision-making, but many effective CDSSs never reach clinical practice. This study aims to explore if and how the SNOWDROP CDSS can be sustainably implemented in general practice, and to derive a blueprint for similar innovative healthcare solutions.

**Materials and Methods:** A two-part qualitative study examined implementation requirements (part one), and feasibility (part two). In part one, the TELOS framework (Technological, Economic, Legal, Operational, and Scheduling) guided interviews with ten stakeholders (GPs, nurse specialist, technological partners, health insurers, medical ethicist). In part two, we conducted ten interviews (seven GPs and four nurse specialists), plus seven interviews with the two main Dutch providers of clinical decision support for GPs. Interviews were transcribed verbatim and analyzed using ATLAS.ti.

**Results:** Participants considered integration into existing decision support systems feasible, but long-term maintenance of the prediction model and knowledge base was a central concern. One of the two providers had the in-house expertise to maintain both. This provider proposed phased regional implementation, supported by an implementation team and an advisory board. GPs and nurse specialists were receptive, provided the system could be fully integrated into their electronic medical record, requires little time to use, and provides concrete, actionable advice. Proactive screening was considered appropriate only when such advice is available, and reimbursement appeared most feasible within existing medication review structures.

**Discussion:** Effectiveness alone does not make a CDSS ready for implementation into routine clinical practice. Sustainable implementation depends on maintenance capacity, integration into existing systems and workflows, reimbursement, and regulation. Combining an early assessment of maintenance capacity with phased, actively supported implementation offers a plausible route to sustainable clinical use and can serve as a blueprint for similar healthcare innovations.

# 1. Introduction

Digital technology is increasingly being integrated into healthcare, aiming to make it safer, more efficient, and more effective [1]. This is especially relevant considering the growing pressure on healthcare systems caused by an aging population, the increased prevalence of chronic diseases, and an imminent shortage of personnel [2]. Besides improving efficiency, technological advancements also hold great potential to support clinical decision-making, guide communication processes such as shared decision-making, and translate fragmented medical evidence into practical, patient-specific guidance for healthcare professionals [3,4]. A promising class of such digital tools is clinical decision support systems (CDSSs), which can integrate prediction models, aggregate medical knowledge, and provide tailored recommendations at the point of care [5]. Yet, many evidence-based digital tools never reach the clinicians and patients they were developed for [6].

A context in which a CDSS can offer particular value is the prevention of medication-related falls among older patients in a primary care setting. Falls are one of the most prevalent causes of injury among people aged 65 and older, and the use of certain medication, known as fall risk increasing drugs (FRIDs), is one of the most important modifiable risk factors [7,8]. In the Netherlands, every four minutes an older adult is admitted to the emergency room due to a fall, and 96,600 older people sustained serious injuries due to falls in 2025 [9]. However, general practitioners (GPs) often lack the tools to identify at-risk patients and to navigate the highly fragmented body of evidence on FRIDs. This makes it difficult to consistently perform structured medication reviews focused on the fall risk in daily practice [10,11].

To address this gap, the SNOWDROP intervention was systematically developed using a user-centered design approach [12]. It consists of an AI-based CDSS, integrated into the GP’s electronic medical record, that combines a prediction model estimating a patient’s fall risk and a knowledge base generating personalized advice on possible medication changes (see section 2.1). Evaluation of the intervention showed significantly improved shared decision-making scores for both GPs and patients, increased patient satisfaction with the communication during the consultation, and reduced decisional conflict experienced by patients [13].

Despite these promising results, effectiveness does not automatically translate into sustained use in daily practice. This implementation gap is particularly evident for CDSSs, where success depends not only on technical performance, but also on fit with clinical workflows, the willingness of stakeholders to maintain and update the underlying knowledge, the legal and ethical conditions under which the system operates, and the availability of a viable economic model to support long-term use [14–16]. Consequently, even innovations that have demonstrated effectiveness in controlled studies often struggle to move beyond the research setting [17]. Understanding which conditions need to be in place to bridge this gap is therefore essential.

This study aims to explore whether and how the SNOWDROP CDSS can be sustainably implemented in routine general practice, and to translate lessons learned into a blueprint for similar interventions. To do so, we draw on a feasibility study consisting of two consecutive parts with complementary perspectives. The first part uses the TELOS framework, which assesses the feasibility of the intervention across five dimensions (Technological, Economic, Legal, Operational, and Scheduling) [18], to systematically map the requirements for broader implementations from the perspective of GPs, technological partners, health insurers, and medical ethics. The second part builds on these findings to assess the technical and commercial feasibility of transferring the CDSS to the two main Dutch providers of clinical decision support for GPs, for durable implementation and maintenance. Together, these studies provide an integrated view of what it takes to move an AI-based CDSS from a successful trial into durable clinical practice.

# 2. Methods

## 2.1 Setting and intervention

General practices in the Netherlands use a GP information system (*Huisarts Informatie Systeem;* HIS) as their electronic medical record. There are two main providers of clinical decision support for Dutch GPs integrated into the HIS. Therefore, the best way to reach Dutch GPs at scale is through these providers. The SNOWDROP CDSS [12] draws on routinely recorded data from the HIS, such as age, gender, and current medication. It combines 1) a prediction model estimating a patient’s fall risk in the coming twelve months, and 2) a knowledge base including advice from over 30 clinical guidelines, which generates personalized advice on possible medication changes. The advice is presented as a list of options, to encourage GP and patient to weigh each option together. Detailed information on the intervention was published elsewhere [12,19].

## 2.2 Design and participants

A qualitative design was applied in both parts of this feasibility study, as this allowed for an in-depth exploration of the requirements for broader implementation, and the technical and commercial feasibility of transferring the CDSS to an external party. Methods and findings are reported in accordance with the Consolidated Criteria for Reporting Qualitative Research (COREQ) [20]. Ethical approval was obtained from the Ethics Review Board of the Faculty of Social and Behavioral Sciences, University of Amsterdam (ref part one: FMG-4772; ref part two: FMG-12993). Both parts of the study were preregistered in the Open Science Framework (OSF; part one: https://osf.io/pg8j2; part two: https://osf.io/9af5y). Informed consent was obtained from all participants.

### 2.2.1 Part one: Implementation requirements

For part one, 8 interviews were conducted with 10 participants: One duo interview with 2 GPs, one duo interview with a GP and a general practice-based nurse specialist for elderly care (hereafter: nurse specialist), three interviews with external technological partners, two interviews with healthcare insurers, and one interview with a medical ethics expert. Stakeholder groups were selected purposively, in order to cover each TELOS dimension with at least one stakeholder (Table 1). Recruitment of the participating stakeholders took place through the network of the researchers. Data collection for part one was carried out between September 2023 and February 2024.

### 2.2.2 Part two: Feasibility

For part two, 10 interviews were conducted (one duo interview) with 7 GPs and 4 nurse specialists. In addition, we interviewed the two main providers of clinical decision support for Dutch GPs. Three interviews were conducted with one representative of the first external party, and four group interviews were conducted with a total of nine representatives of the second external party, in varying compositions. GPs and nurse specialists were recruited by addressing Dutch primary care associations throughout the country. The two external technological partners were contacted by the researchers, and subsequently selected the relevant representative(s) for each interview themselves. Data collection for part two was carried out between April 2025 and December 2025.

## 2.3 Interviews

### 2.3.1 Part one: Implementation requirements

In part one, online interviews were conducted by one researcher (LW). For each stakeholder group, a semi-structured interview guide was created. The questions were based on the TELOS framework [18]. The TELOS framework does not provide interview questions, it merely provides dimensions to take into consideration. We formulated questions for each of these dimensions, and determined in advance which dimensions were relevant for which stakeholder group. Table 1 shows the topics, stakeholder groups, and an example question for each dimension. The interview guides can be found on OSF (https://osf.io/pg8j2).

**Table 1**
Overview of the TELOS framework, stakeholders, example questions

| Dimension | Core question | Topics | Stakeholder groups | Example question |
| --- | --- | --- | --- | --- |
| Technological | How can the system be built, integrated, and maintained? | Technical feasibility, data storage, record integration, maintenance | Technological parties | What is the usual procedure of maintaining a module within your system? |
| Economic | How can the costs be covered? | Implementation and maintenance costs, insurance coverage and its requirements, differences between insurers | GPs and nurse specialists, technological parties, insurers | What are the requirements for eligibility for reimbursement? |
| Legal | To what extent is it legally and ethically acceptable? | Ethical concerns, screening and prioritizing patients, legal objections, predicting and communicating a health risk | GPs and nurse specialists, technological parties, medical ethicist | Is it ethically and legally acceptable to screen patients for a health risk without them contacting the GP? |
| Operational | How does it fit daily practice? | Workflow, responsibilities, collaboration between professionals, barriers, necessary alterations | GPs and nurse specialists | Who is responsible for which task in the workflow? |
| Scheduling | How can it be implemented within a realistic timeframe? | Timeline, potential delays, stakeholders to consider | Technological parties | Which steps in the implementation process might cause delays? |

### 2.3.2 Part two: Feasibility

For the online interviews with GPs and nurse specialists, the first four interviews were conducted by two researchers (JC, LW), the other six by one researcher (JC). The interviews with external parties, held online and in person, were conducted by LW. For the second party, other members of the research team (JvW, JC, SM) joined to provide more background information. This was not necessary for the first party, as they already had prior knowledge through earlier collaboration. The interview guides can be found on OSF (https://osf.io/9af5y).

The interviews with GPs and nurse specialists began by providing information on the CDSS and a summary of the trial results [13], as participants had no experience with our system. We then discussed perceived usefulness (e.g. to what extent is this tool something you would use in practice and why?), fit with participants’ specific workflow (e.g. which steps of the intervention would be performed by which person in your practice?), conditions for using the tool (e.g., which changes would have to be made before they consider implementation in practice a realistic option), ethical considerations (e.g., who is responsible when a prediction model plays a role in medical decision-making?), and financing (e.g., how would your practice finance a CDSS or tool like ours?).

The interviews with two external parties covered the commercial and technical feasibility of fully handing over the intervention to one of these parties for implementation and maintenance. During interviews, we discussed how the intervention can be implemented (e.g., how can our intervention components be implemented into your existing interface?), further development and maintenance of the intervention (e.g., what in-house knowledge is needed for you to maintain the knowledge base behind the tool?), financial aspects (e.g., what are the costs of implementing our intervention into your existing infrastructure), and fully transferring our intervention to the external parties as the end goal (e.g., which changes might be needed in our intervention to fully transfer it to your company in the future?).

## 2.4 Data analysis

All interviews were recorded and transcribed verbatim. Transcripts were analyzed in ATLAS.ti. A subset of the data (2 transcripts from part one, and 2 transcripts from part two) was coded by two authors. Coding was well aligned, and any disagreement was resolved through discussion. The general inductive approach, which provides a structured set of procedures for analyzing qualitative data, was used for coding the data [21]. The upper-level codes were based on the topics of the interview guide, and the lower-level codes were derived from the raw data. These latter codes arose from an iterative process of coding subsets of the data and recoding these subsets every time new themes and codes arose. Subsequently, the codes were organized in a hierarchical coding frame. Given the practical, requirements-oriented nature of the interviews, findings are reported as summarized descriptions, rather than illustrated with participant quotations.

# 3. Results

## 3.1 Part one: Implementation requirements

The results from part one are structured within the TELOS model concepts, as visualized in the coding frame (Figure 1).

### *3.1.1 Technological*

The external parties did not expect integration to be the main challenge. Incorporating both components of the intervention (i.e., the prediction model and the knowledge base) into an existing CDSS was considered feasible. Instead, the central concern that arose was long-term maintenance. The prediction model should be updated periodically, and the knowledge revised whenever guidelines change or new ones are introduced. The implementing party should be able to perform these updates independently, given that the intervention is ultimately intended to be handed over fully and that ongoing involvement of the research team cannot be assumed indefinitely. GPs added that, to avoid manual data entry and to save time, the CDSS must extract data automatically from the electronic medical record.

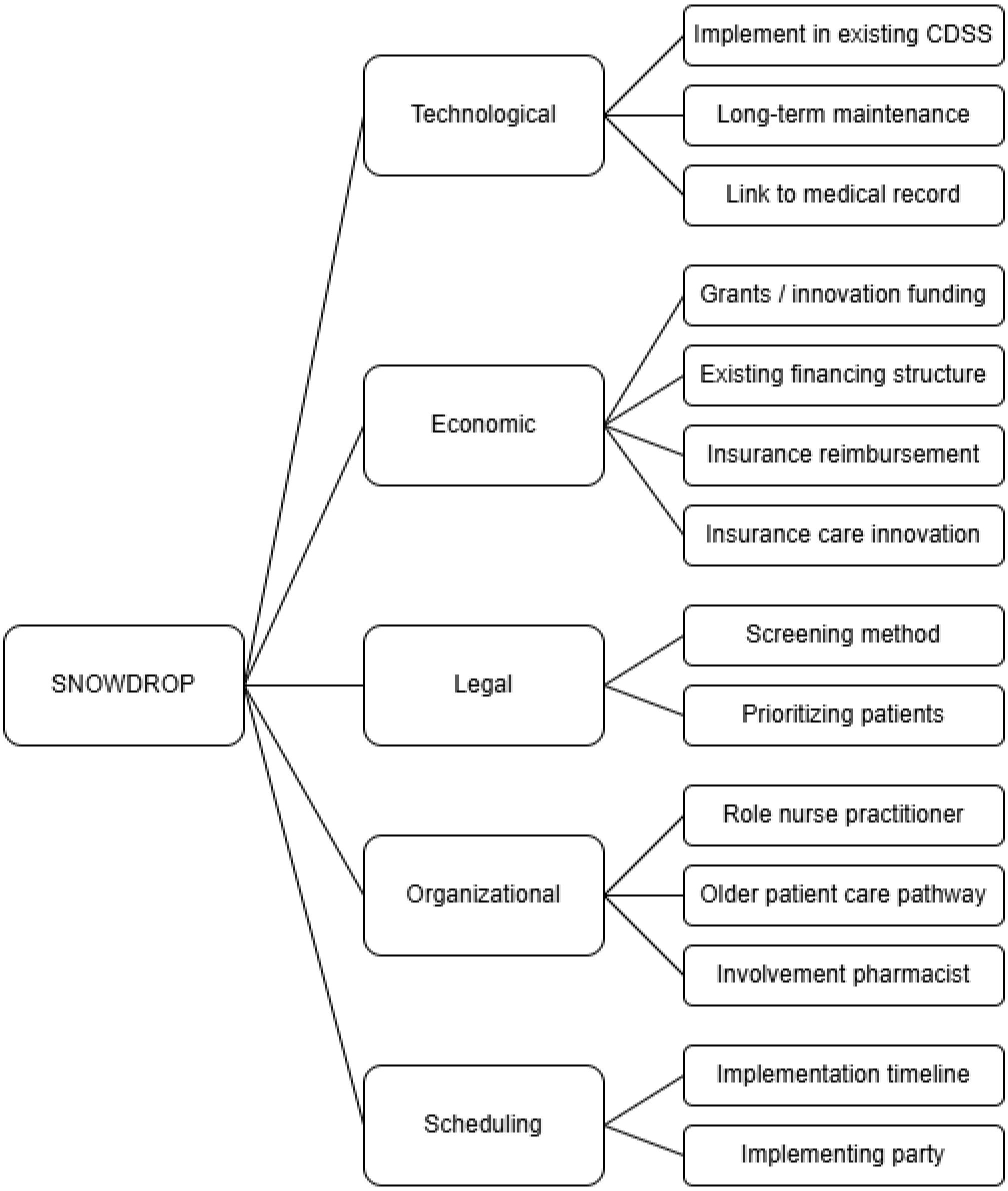

**Figure 1.** Coding frame part one

### *3.1.2 Economic*

Implementation by an external party may involve costs, and it is not always clear which party is responsible for covering those. Participants noted that grants and innovation funding could provide a route for initial financing. Furthermore, they indicated that once the system is implemented, it would fall within the provider’s existing financing structure, after which the research team would not be responsible for maintenance costs.

Fitting the intervention within an existing reimbursement structure was considered much easier than creating a new one. Insurers indicated that medication reviews are part of standard care and can be reimbursed as such, and that the intervention could fall within this category. GPs agreed and would claim it as a regular medication review. Classifying it as a new fall prevention-related consultation would require substantially more effort. Several healthcare insurers also offer dedicated innovation funding, which could support implementation and further evaluation. These routes are relatively new and differ significantly between insurers, as reflected in insurers' responses ranging from enthusiasm to skepticism and reservations about cost-effectiveness and the effort of new funding arrangements.

### *3.1.3 Legal*

No legal objections were raised; the discussions centered around ethical considerations, particularly the distinction between reactive and proactive screening. Reactive screening, in which a fall risk alert is displayed when a patient consults the GP for another reason, raised few concerns. The GP can share this information and schedule a follow-up. For proactive screening, actively estimating risks for all patients aged 65 and older, there was no clear consensus on what is permissible, but participants stressed that proactive contact is only appropriate when a meaningful course of action is available, to prevent anxiety about a risk that cannot be addressed. When the GP’s capacity is insufficient, at-risk patients should be prioritized by both their level of risk and the potential gain from intervening. For the CDSS, this implies that a list of at-risk patients is only useful for proactive screening when combined with actionable advice and ideally also support in prioritization.

### *3.1.4 Operational*

Participants indicated that the nurse specialist can take on a substantial part of the preparatory work, including inviting patients, discussing non-medication-related advice, and reviewing the system’s medication recommendations for the GP. This opens up possibilities for integrating the intervention into the existing care pathway for older patients while minimizing the time required from the GP. Participants also see potential for involvement of the pharmacist, who often performs comparable preparatory work for regular medication reviews. A barrier is that pharmacists work in a different information system from GPs. Without data from the GP system, the prediction model cannot estimate a patient’s risk, and the knowledge base can only generate advice based on current medication, which is complete but less personalized.

### *3.1.5 Scheduling*

It is too early to draw conclusions about the implementation timeline. Participants indicated that the duration depends on which party will be implementing, the number of necessary adaptations, the time of year at which implementation starts, and whether implementation is phased. Close contact with the implementing party throughout the process is essential.

## 3.2 Part two: Feasibility

The results from interviews with GPs and nurse specialists are structured in accordance with the code tree depicted in Figure 2, followed by the implementation possibilities as discussed with two external parties.

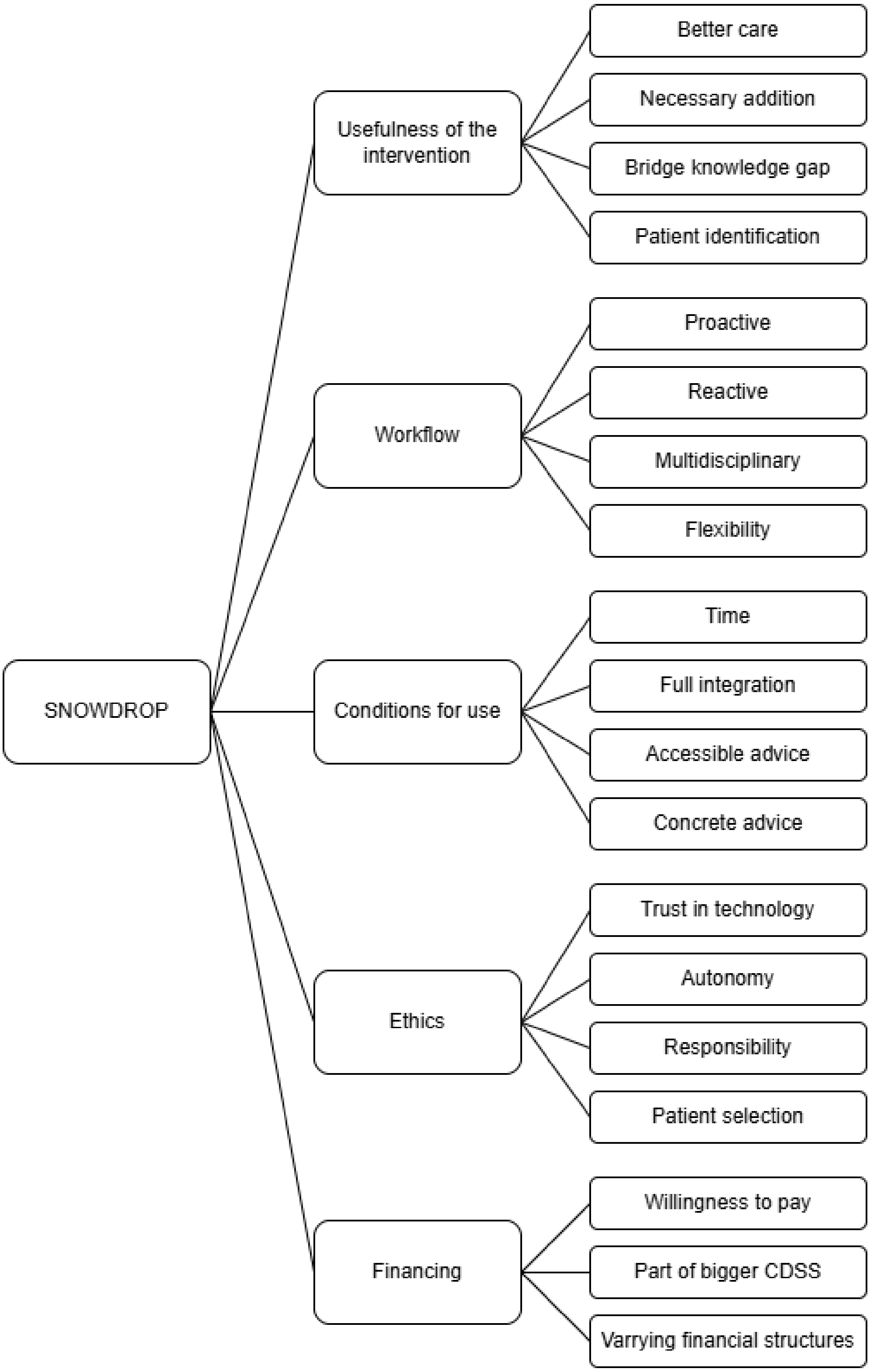

**Figure 2.** Coding frame part two

### *3.2.1 Usefulness of the intervention*

Overall, GPs and nurse specialists responded positively to the proposed intervention. They indicated that fall prevention with a focus on medication is currently not well embedded in primary care, and that the intervention would offer a welcome (and arguably necessary) addition. They expect the intervention to lead to better care, bridge a knowledge gap (i.e., aggregate medication-related fall prevention guidelines), and identify patients at risk who might otherwise have been overlooked.

### *3.2.2 Workflow*

Two workflows were discussed, mirroring the distinction between proactive and reactive screening that was identified in part one (3.1.3). Most GPs preferred a proactive workflow. This would entail generating a list of all patients with a high fall risk and proactively reaching out to them to schedule a consultation to discuss their medication. Others indicated they would prefer to operate reactively, meaning they would receive an alert whenever they are seeing a patient with a heightened fall risk for something else. The main argument for the proactive workflow was the risk that alerts are ignored.

Furthermore, participants pointed out that fall prevention involves multiple parties. Beyond GPs, they see a role for the nurse specialist, pharmacist, and even geriatricians in secondary care. GPs stressed that not every task should fall on their shoulders. However, they also warned that fully deploying this intervention via geriatricians comes with the risk of excluding a substantial group of older patients: those not (yet) under specialist care, for whom participants considered a preventive approach especially valuable.

Lastly, the exploration revealed that workflows differ substantially between practices. Participants therefore stressed that the intervention should offer sufficient flexibility to fit within each practice’s existing way of working, rather than imposing a single workflow.

### *3.2.3 Conditions for use*

The most frequently mentioned condition concerned the time burden. The intervention should not cost the GP or nurse specialist too much additional time, and ideally should save time, or it would likely not be used. This also requires full integration into the GPs’ existing information system, so that data extraction happens automatically, avoiding manual data entry. This also avoids a situation in which multiple stand-alone systems exist alongside one another. The advice itself should be accessible from within the GP’s own system, so that it can easily be consulted whenever deemed relevant. In addition, the advice should be concrete, brief, unambiguous, and offer a clear course of action.

### *3.2.4 Ethics*

GPs and nurse specialists identified few risks associated with the intervention, which were clearly outweighed by the perceived benefits. They expressed a relatively high level of trust in technology. They did not perceive their autonomy to be compromised, and described the CDSS as a supportive tool with their own clinical judgement ultimately remaining the decisive factor. They also stated that they would feel free to deviate from the system’s advice when their own assessment points in a different direction. Some GPs noted that responsibility is partly shared with the patient through shared decision-making. When there is insufficient time or capacity to invite all high-risk patients, GPs would weigh the level of risk against the potential gain from intervening, prioritizing patients with several actionable options. They wished for the tool to support them in this decision.

### *3.2.5 Financing*

GPs were willing to pay for the intervention, although some argued that health insurers should play a bigger role in financing such systems. Most preferred paying a single fee for a complete CDSS, rather than purchasing separate modules, and expected very limited uptake of a separately priced, stand-alone module, even within the CDSS they already use. The financial structure differed between practices. Decisions were either made at the level of the individual practice, or at the level of a practice group.

### *3.2.6 Implementation possibilities*

The interviews with two external parties explored potential implementation possibilities. A central point of discussion was the future maintenance of the prediction model and knowledge base after implementation. One of the parties indicated having in-house data scientists with sufficient expertise to integrate and maintain both components in their current form. Contrastingly, the other party lacks in-house expertise and infrastructure to maintain or update the prediction model and knowledge base over time.

As independent implementation and maintenance would be possible with the first party, the implementation process was further explored. The implementation process could be financed through their existing innovation structure, using innovation funds. The external party proposed a phased implementation approach. Implementation would start regionally in a controlled setting. As a first step, the prediction model would be implemented to aid GPs in identifying at-risk patients. In parallel, the full intervention would be piloted in a small number of practices for additional research purposes, to assess the quality of the implementation. Afterward, the intervention would have to be compliant with the medical device regulation (MDR) and obtain CE marking. Once this has been obtained, the full intervention can be implemented regionally and, if desired, subsequently also in other regions.

Throughout implementation, there should be active guidance through training, promotion, and a dedicated implementation team, as uptake cannot be assumed once a tool is technically available. In the first phase, this team could be supported by an interdisciplinary advisory board with researchers from relevant domains (e.g., communication science, medical informatics) providing up-to-date information on the intervention and a structured channel for addressing questions. After the implementation phase, the intervention could be fully transferred to the external party without further involvement of the research team.

# 4. Discussion

## 4.1 Principal findings

This study explored if and how the SNOWDROP CDSS can be sustainably implemented in routine general practice. The findings show that, although the intervention is perceived as useful and addresses a recognized gap in fall prevention, sustainable implementation depends on technological, economic, legal, operational, and scheduling factors beyond the intervention’s demonstrated effectiveness. This is consistent with earlier work showing that CDSS uptake is shaped just as much by contextual fit as by clinical performance [14,22].

The two parts complemented each other: part one mapped the requirements for implementation across a broad range of stakeholders, whereas part two further explored these requirements with the intended users and with the two external parties that could potentially implement the system. This showed, for example, that the maintenance requirement identified in part one could only be met by one of the external parties and not by the other.

The goal for our intervention was to fully transfer the system, including its maintenance, to an existing external company. This study, therefore, focused on that route entirely. This route suits the Dutch context, in which GPs use many different information systems that the two main decision support providers already connect to. Other routes, such as continued maintenance by the research team or a start-up, may suit other settings.

## 4.2 Lessons beyond SNOWDROP

First, maintenance should be assessed before an intervention is handed over. The two main components of a prediction-based CDSS each have their own needs for maintenance. The prediction model must be updated over time, and the knowledge base revised as guidelines change. In this study, one prospective implementation party had in-house data scientists to do both, whereas the other would have needed a long-term partnership with the research team. If the research team remains involved in the maintenance, funding for this must be secured on the academic side.

Second, a CDSS should be integrated into existing systems. Participants in our study saw integration within the electronic medical record not merely as a convenience, but as a precondition for use. Stand-alone systems are expected to see limited uptake, regardless of other clinical benefits [23]. This preference for efficiency might be typical of the Netherlands and northern Europe, and may differ in settings where clinicians accept more time-consuming systems.

Third, workflows differ between practices, so a CDSS should allow flexible usage and distribution of tasks, rather than impose a single pathway [24]. Delegation also requires access to the right data. Within a general practice, all caregivers have access to the electronic medical record. The pharmacist, however, works in a different environment, making it difficult to delegate tasks to someone external to the GP.

Fourth, participants considered proactive screening appropriate only when followed by actionable advice, and voiced a need for support in prioritizing patients with the highest potential gain. Prediction models, including ours, typically estimate risks without providing the expected benefit of intervening. It is therefore important to accompany risk predictions with actionable advice (in our case based on the knowledge base).

Finally, implementation becomes easier when it fits existing reimbursement and regulatory routes. Reimbursement within the existing medication review category was considered far more feasible than creating a new category. Also, regulatory requirements such as MDR compliance play a big role in the feasibility of implementation. Although these requirements are specific to the European context, the underlying lesson is likely applicable to other contexts as well.

Taken together, these lessons suggest a blueprint in which feasibility is assessed across all TELOS dimensions, handover to an external party is preceded by a structured exploration of their technical capacity, a phased implementation process is combined with active implementation support, and an interdisciplinary advisory board ensures continuity of expertise until implementation is complete. Such a structure is a first step towards closing the gap between the development of effective digital health innovations and their adoption in everyday practice.

## 4.3 Limitations and future research

This study has several limitations. First, it was conducted within the Dutch primary care setting, in which GPs play a strong gatekeeping role and are supported by nurse specialists. Findings on workflow, reimbursement, and the division of tasks may therefore not translate directly to healthcare systems with different structures. Second, although a diverse set of stakeholders was included, the number of participants per type of stakeholder was sometimes low (e.g., two insurers, one medical ethicist), meaning views from these groups may not always represent the full range of positions in the field. Lastly, this study assessed the feasibility of implementing the intervention before the start of the implementation process. While this is a core strength of the study, as it can facilitate the actual implementation process, it also means that views expressed in this study might change once stakeholders are confronted with the practical realities of implementation. Future research should therefore follow the full implementation process, including a prospective evaluation of whether the proposed phased implementation strategy achieves the anticipated uptake, and whether the blueprint derived here generalizes to other innovative health interventions and other clinical domains.

# 5. Conclusion

This study shows that a CDSS with demonstrated effectiveness is not automatically ready for implementation into clinical practice. Sustainable implementation depends on maintenance capacity, integration into existing systems and workflows, reimbursement, and regulation. For SNOWDROP, a phased implementation process, supported by an interdisciplinary advisory board and an active implementation team, offers a plausible route from a successful trial to durable clinical use, and may serve as a blueprint for the implementation of similar innovations in healthcare.

## FUNDING

Nederlandse Organistatie voor Wetenschappelijk Onderzoek (NWO) – Top-up [https://doi.org/10.61686/JZLMH37109] and Take-off [https://doi.org/10.61686/IPNSU73001]

## CONFLICTS OF INTEREST

None.

## AUTHOR CONTRIBUTIONS

**Leonie Westerbeek:** Conceptualization, Data Curation, Formal Analysis, Funding Acquisition, Investigation, Methodology, Writing – Original Draft. **Stephanie Medlock:** Conceptualization, Investigation, Methodology, Writing – Review & Editing. **Annemiek Linn:** Conceptualization, Methodology, Writing – Review & Editing. **Jeremy Casper:** Investigation, Formal analysis, Methodology. **Ameen Abu-Hanna:** Conceptualization, Funding Acquisition, Investigation, Methodology, Writing – Review & Editing. **Julia van Weert:** Conceptualization, Funding Acquisition, Investigation, Methodology, Writing – Review & Editing.